\documentclass{article}
\usepackage[T1]{fontenc}
\usepackage{float}
\usepackage{graphicx}
\usepackage{booktabs}
\usepackage{authblk}
\usepackage[tableposition=top]{caption}
\usepackage{amsmath,amssymb,amsthm}
\usepackage[colorlinks=true,linkcolor=blue,citecolor=blue,urlcolor=blue]{hyperref}

\renewcommand{\arraystretch}{1.5}

\newtheorem*{remark}{Remark}

\title{Torus bubble for three immiscible fluids}
\author{Fabrice Delbary}
\affil{University of Toulouse, CNRS, CBI, IMT, Toulouse, France}
\affil{\href{mailto:fabrice.delbary@cnrs.fr}{fabrice.delbary@cnrs.fr}}
\date{}

\begin{document}
\maketitle
% \tableofcontents

\begin{abstract}
To date, all known stable soap bubble clusters containing a bubble of genus greater than $0$ have a complicated geometry \cite{delbary_2025,delbary_2026}. However, as shown in \cite{delbary_2025}, when immiscible fluids are considered, a torus bubble can be obtained in a cluster of five bubbles with a simple geometry. In fact, a torus bubble can already be obtained with only three immiscible fluids. This simple configuration has probably been observed before by mathematicians, physicists or biologists, but we were unable to find any concise description of such a cluster in the literature. We therefore propose a short discussion of this cluster of three immiscible fluids exhibiting a torus bubble.
\end{abstract}

\section{Introduction}\label{intro}
Stable soap bubble clusters minimise the sum of the interface areas for prescribed bubble volumes. When immiscible fluids are considered, the interface areas are weighted by surface tensions. This allows a wider range of topologies for such clusters. For instance, a cluster of immiscible fluids need not satisfy Plateau's laws \cite{morgan-book}, which hold for soap bubble clusters \cite{almgren-taylor,plateau,taylor}. A further simple illustration of this difference is given in the present document. Indeed, by the double bubble theorem \cite{hutchings-morgan-ritore-ros} and the triple bubble theorem \cite{milman-neeman}, the only area-minimising clusters (global minimisers) with at most three bubbles are the standard clusters. More generally, from Remark~1.10 of \cite{milman-neeman}, the stable clusters of at most three bubbles with $\mathbb{S}^0$-symmetry are standard clusters as well. As a consequence, no stable $\mathbb{S}^0$-symmetric soap bubble cluster with at most three bubbles can contain a torus bubble. With immiscible fluids and suitable surface tensions, however, an $\mathbb{S}^0$-symmetric triple bubble containing a torus bubble can be obtained.

In fact, it can easily be shown that, for the surface tensions chosen below, no cluster having the topology of a standard triple bubble can be an energy minimiser: as recalled in Section~\ref{standtri}, force balance would require the six surface tensions to be the edge lengths of a tetrahedron, and the tensions \eqref{torsurften} of Section~\ref{torbu} do not meet that condition. It is also worth noting that three is the minimum number of immiscible fluids required to obtain a torus bubble: indeed, by \cite{lawlor}, the double bubble theorem holds for immiscible fluids, which rules out torus bubbles for two immiscible fluids.

\section{Standard triple bubble}\label{standtri}
Consider a cluster of three immiscible fluids, denoted by $1,2,3$, having the topology of a standard triple bubble, and denote the exterior domain by $0$. For distinct $i,j\in\{0,1,2,3\}$, the surface tension of the interface between $i$ and $j$ is denoted by $\gamma_{ij}=\gamma_{ji}$.
\begin{figure}[H]
\centering
\includegraphics[scale=0.2]{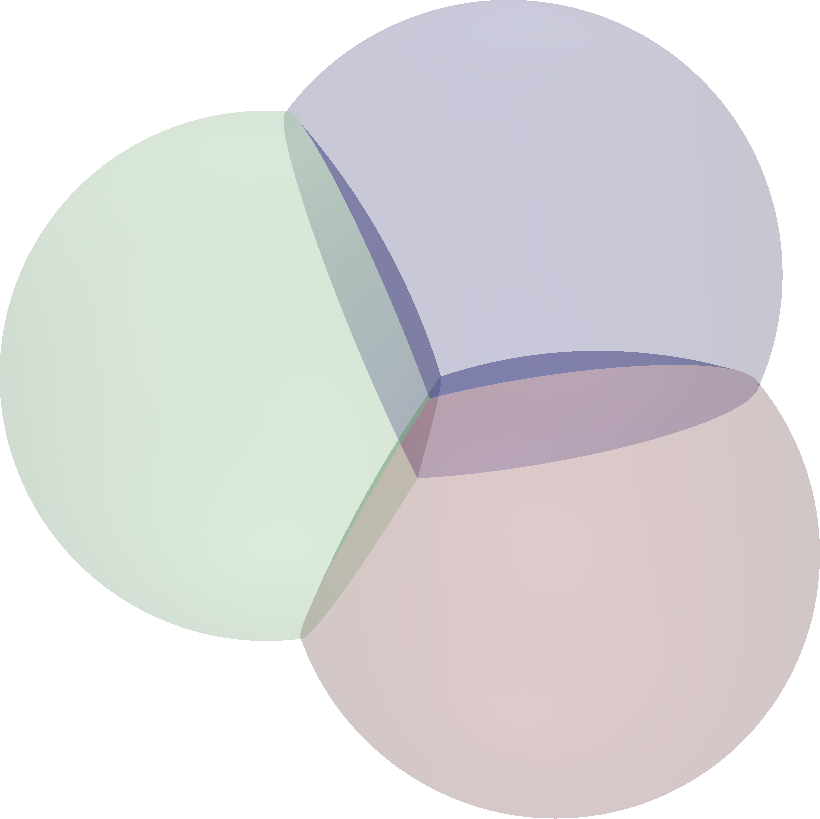}
\caption{Standard triple bubble.}
\label{standardtriple}
\end{figure}
Force balance along the triple lines implies that the surface tensions satisfy the triangle inequalities
\begin{equation}\label{intri}
\gamma_{ik}<\gamma_{ij}+\gamma_{jk}\qquad\text{for all distinct }i,j,k\in\{0,1,2,3\}.
\end{equation}
Force balance at the tetrahedral vertices further implies that the surface tensions are the edge lengths of a tetrahedron \cite{hallberg_bulatov_reed_kumar}, that is, that they satisfy \eqref{intri} and that their Cayley--Menger determinant
\begin{equation}\label{came}
D_3=\frac{1}{288}\begin{vmatrix}
0 & 1 & 1 & 1 & 1\\
1 & 0 & \gamma_{01}^2 & \gamma_{02}^2 & \gamma_{03}^2\\
1 & \gamma_{01}^2 & 0 & \gamma_{12}^2 & \gamma_{13}^2\\
1 & \gamma_{02}^2 & \gamma_{12}^2 & 0 & \gamma_{23}^2\\
1 & \gamma_{03}^2 & \gamma_{13}^2 & \gamma_{23}^2 & 0
\end{vmatrix}
\end{equation}
is positive. The quantity $D_3$ is then the squared volume of that tetrahedron.

\section{Torus bubble}\label{torbu}
Consider the surface tensions
\begin{equation}\label{torsurften}
\gamma_{01}=1,\quad \gamma_{02}=1.8,\quad \gamma_{03}=1.8,\quad \gamma_{12}=1,\quad \gamma_{13}=1,\quad \gamma_{23}=1.8,
\end{equation}
together with the equal volumes $V_i=1/3$, $i\in\{1,2,3\}$.

\begin{figure}[H]
\centering
\includegraphics[width=0.32\textwidth]{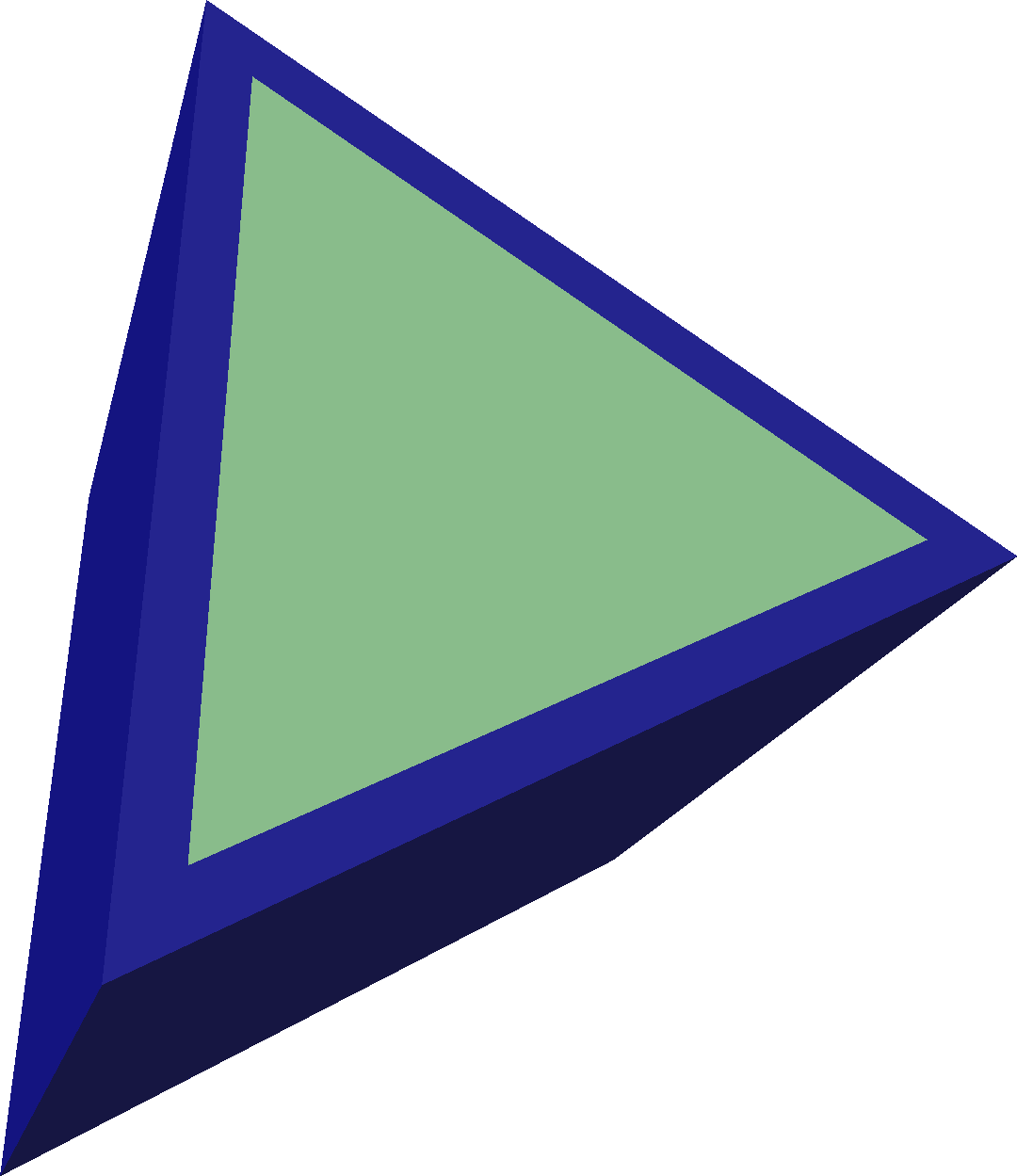}\hfill
\includegraphics[width=0.32\textwidth]{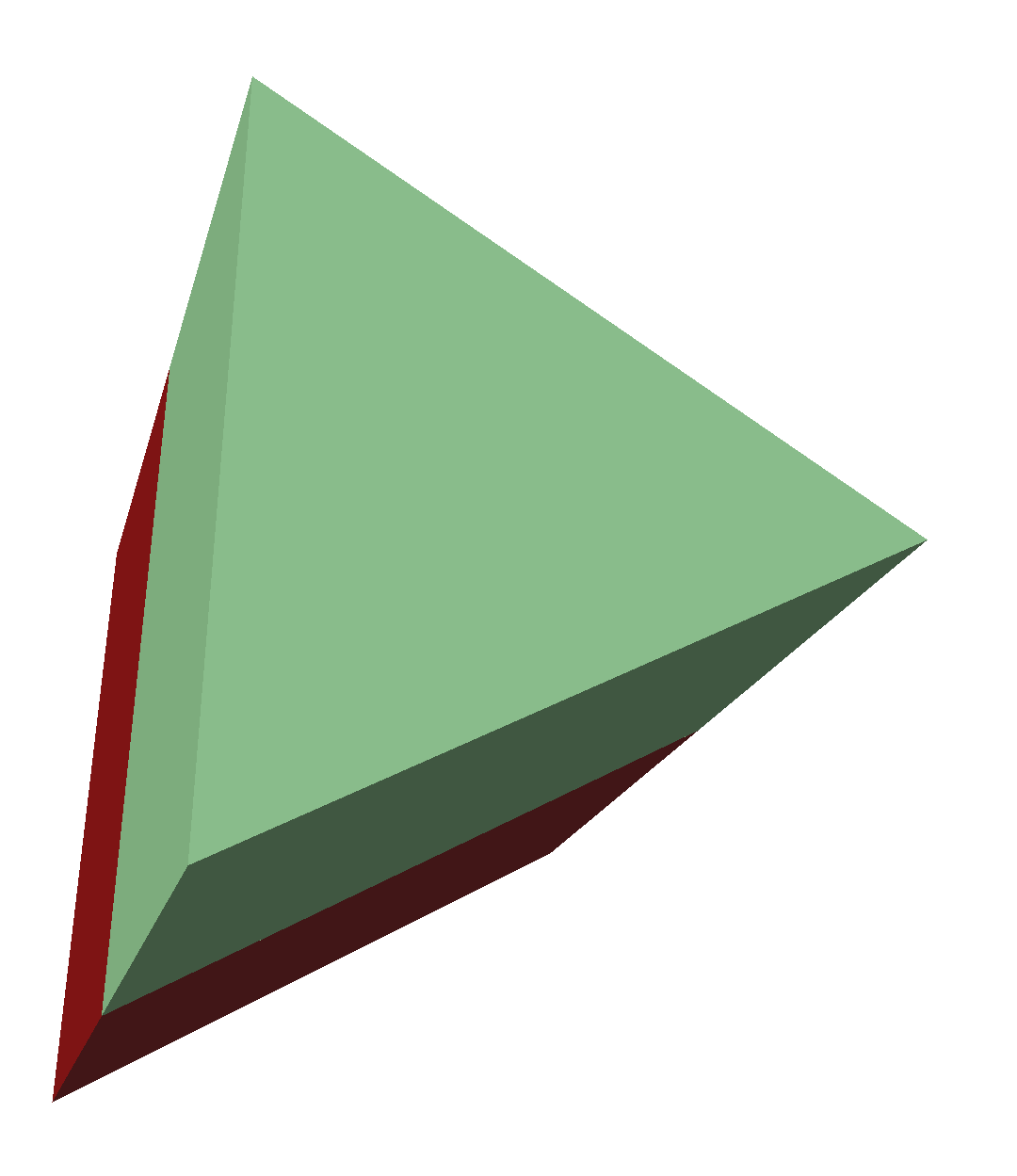}\hfill
\includegraphics[width=0.32\textwidth]{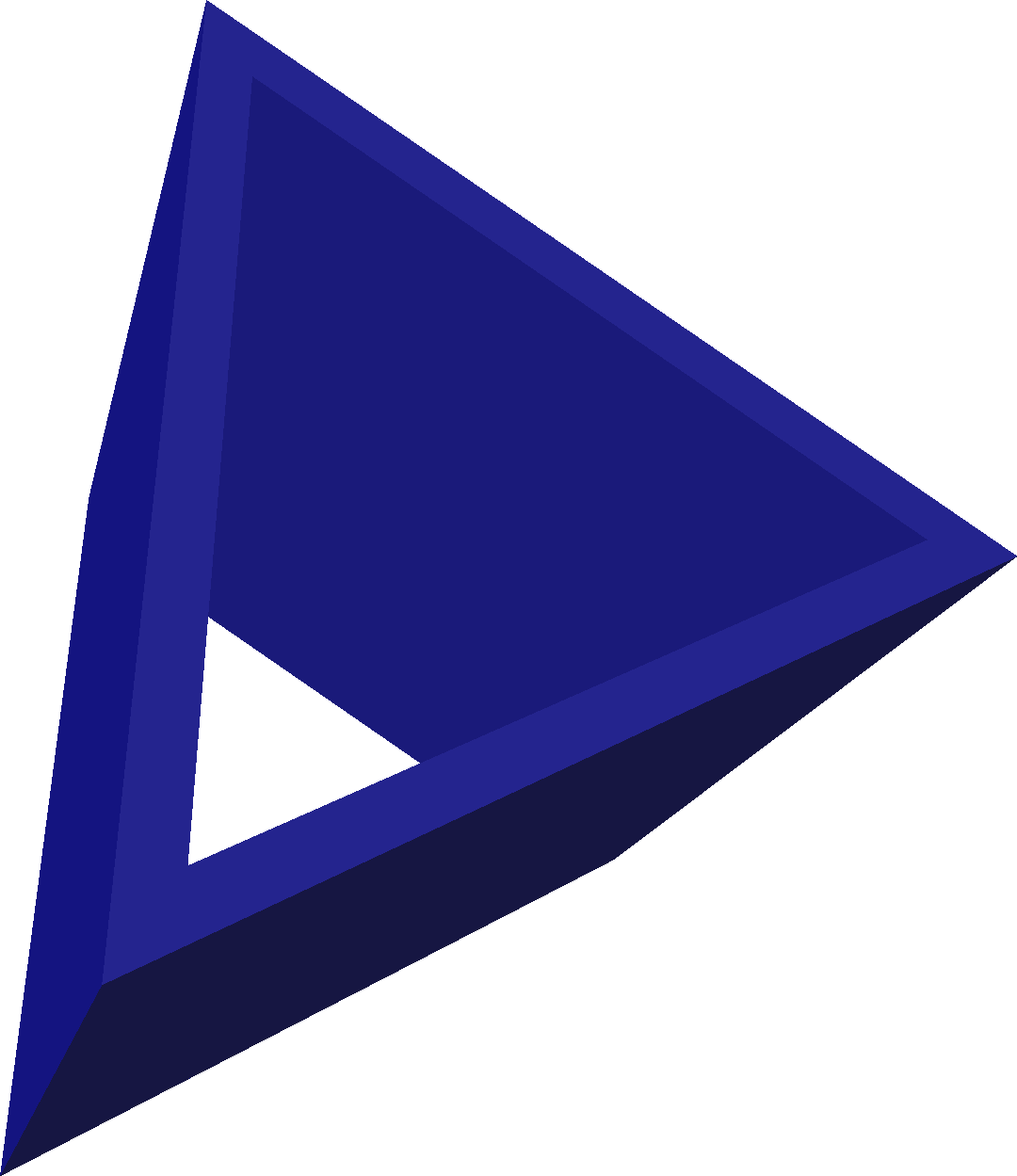}
\caption{Starting configuration.}
\label{initclu}
\end{figure}

\begin{figure}[H]
\centering
\includegraphics[width=0.32\textwidth]{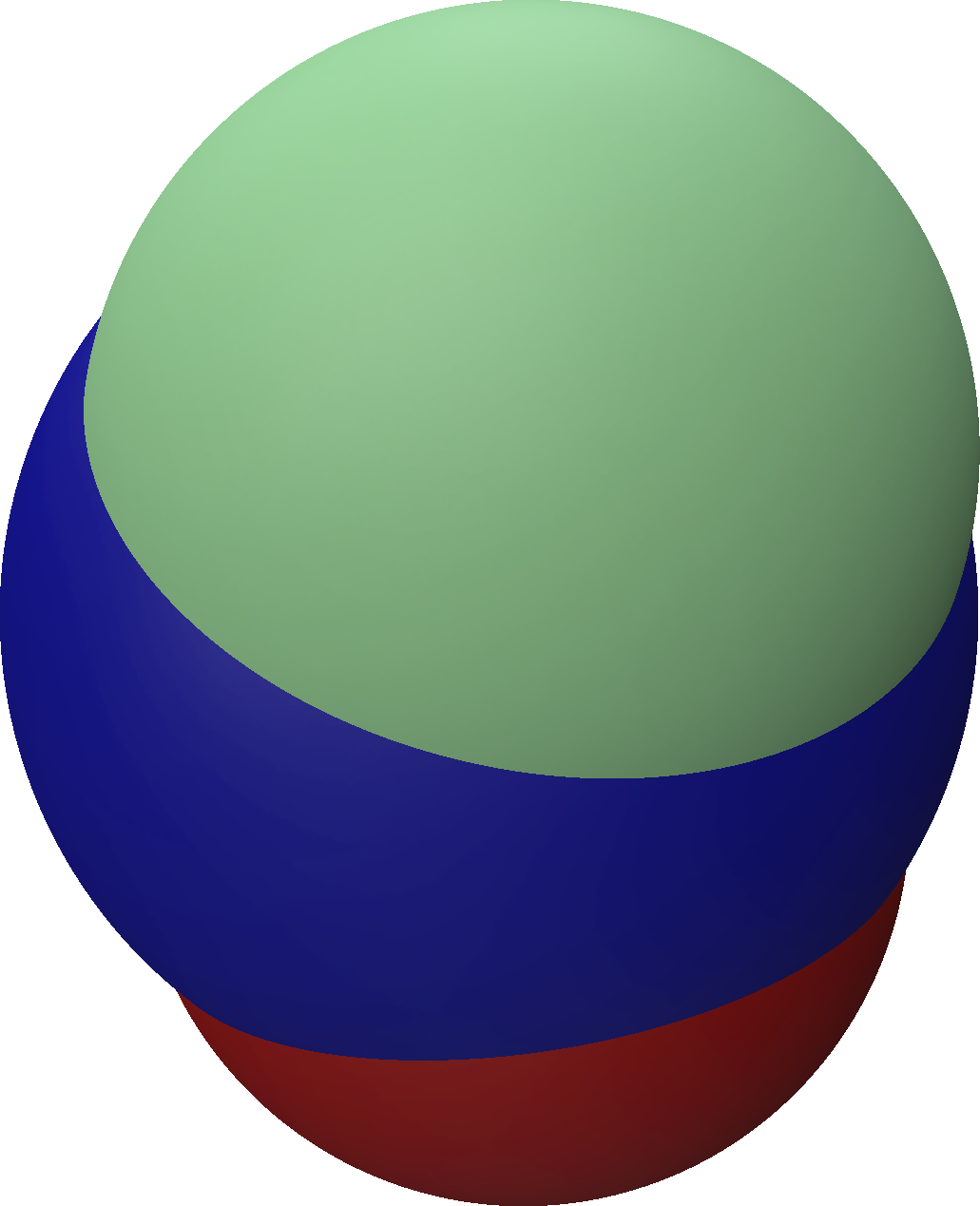}\hfill
\includegraphics[width=0.32\textwidth]{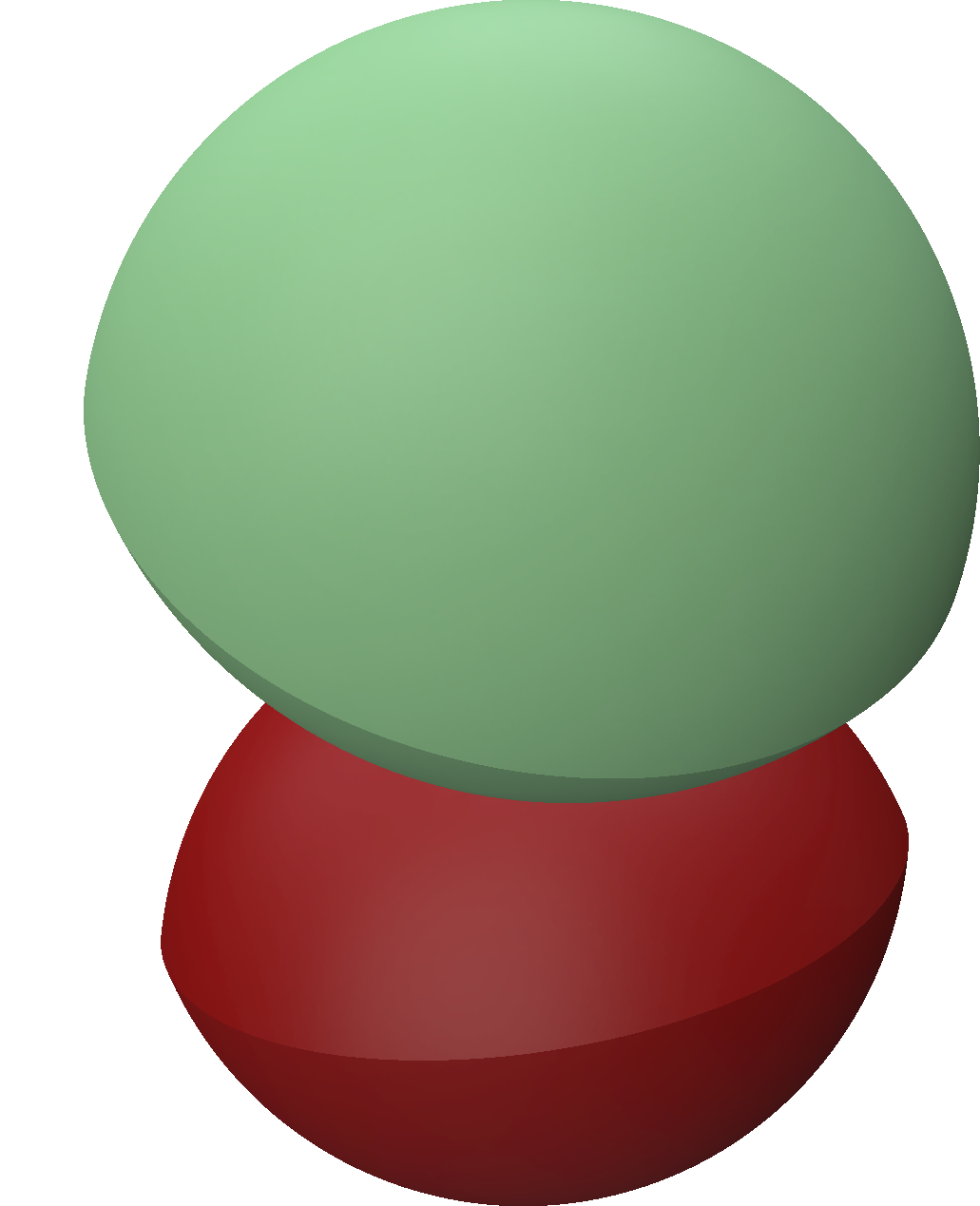}\hfill
\includegraphics[width=0.32\textwidth]{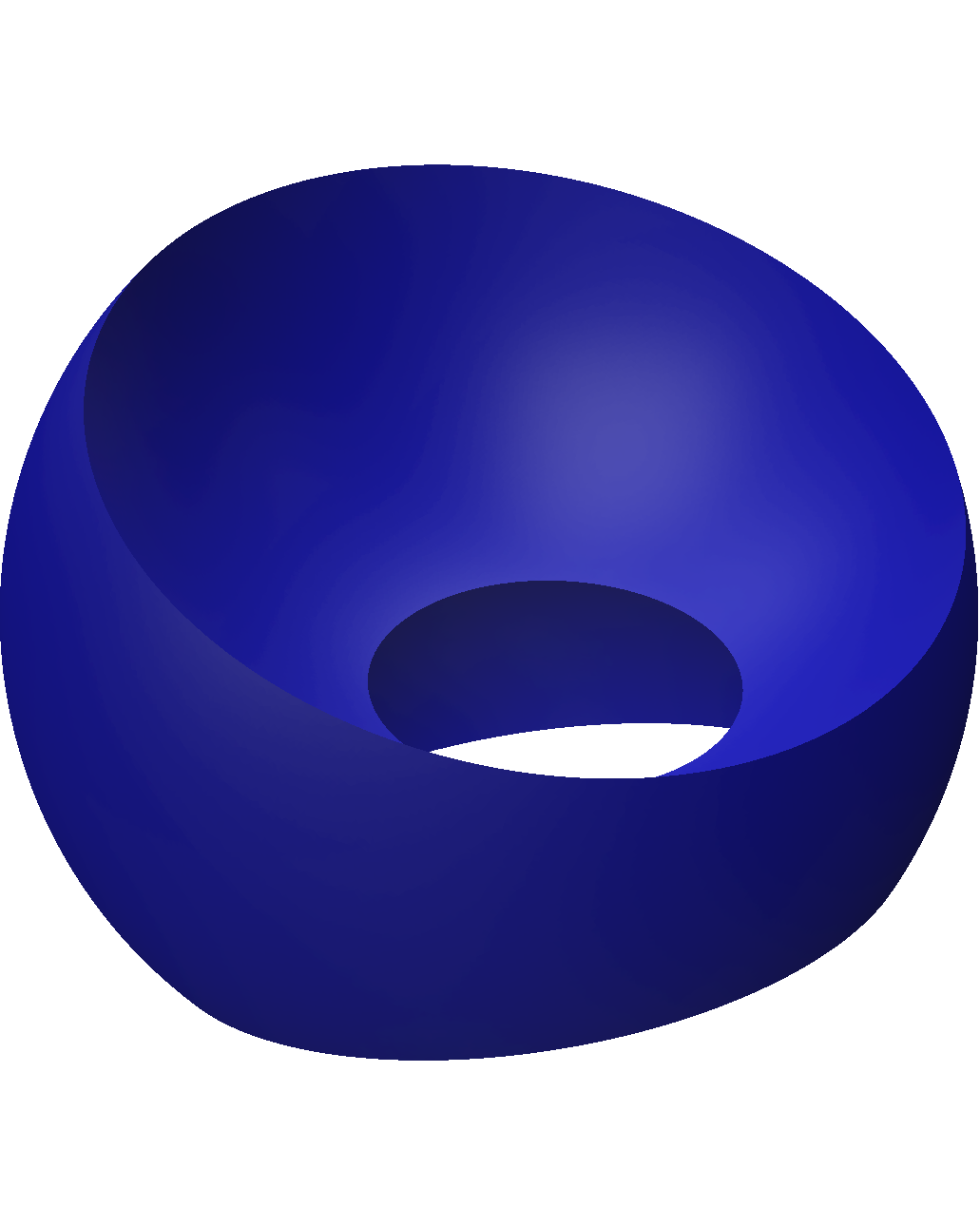}
\caption{Stable cluster.}
\label{endclu}
\end{figure}

These surface tensions satisfy the triangle inequalities \eqref{intri}; hence, by \cite{white}, a least-energy configuration exists for these surface tensions. Their Cayley--Menger determinant \eqref{came}, however, is negative: $D_3=-0.017496$. Consequently, no energy minimiser, not even a local one, can have the topology of a standard triple bubble. Instead, we look for a minimiser in which the triple line involving $0$, $2$ and $3$ is absent; we achieve this by surrounding the double bubble $2$--$3$ with bubble $1$ (Figure~\ref{initclu}) and let the cluster evolve to the stable configuration of Figure~\ref{endclu}. The computations were carried out with the Surface Evolver, developed by Kenneth Brakke \cite{brakke}.
In both figures, bubble $1$ is blue, and bubbles $2$ and $3$ are green and red, respectively.
Note that this cluster fulfils the topological part of Plateau's laws: the interfaces meet three at a time along triple lines. The angles along these lines are not $120^\circ$, however, but are determined by the surface tensions through force balance. The stable cluster is not axisymmetric, but it seems to have two orthogonal planes of symmetry. Moreover, for each interface, the best-fitting sphere (or plane) through its vertices suggests that the interfaces are spherical, the interface between $2$ and $3$ being planar. For each interface, let $d$ be the largest distance from one of its vertices to the best-fitting sphere (to the best-fitting plane for the interface between $2$ and $3$), and let $L$ be the diameter of the interface, that is, the largest distance between two of its vertices. Each discretisation is characterised by $h$, the length of the longest triangle edge of the mesh. Table~\ref{devtab} reports the relative deviation $d/L$ of each interface for several values of $h$.
\begin{table}[H]
\centering
\renewcommand{\arraystretch}{1.2}
\caption{Relative deviation of each interface from its best-fitting sphere (plane for the interface $(2,3)$).}
\begin{tabular}{ccccc}
\toprule
 & \multicolumn{4}{c}{Relative deviation $d/L$}\\
\cmidrule(l){2-5}
Interface & $h=2\times10^{-2}$ & $h=1\times10^{-2}$ & $h=4\times10^{-3}$ & $h=2\times10^{-3}$\\
\midrule
$(0,1)$ & $5.1\times10^{-5}$ & $1.4\times10^{-5}$ & $2.2\times10^{-6}$ & $6.3\times10^{-7}$\\
$(0,2)$ & $7.0\times10^{-5}$ & $1.5\times10^{-5}$ & $3.2\times10^{-6}$ & $8.7\times10^{-7}$\\
$(0,3)$ & $6.3\times10^{-5}$ & $1.6\times10^{-5}$ & $3.2\times10^{-6}$ & $9.0\times10^{-7}$\\
$(1,2)$ & $7.9\times10^{-5}$ & $1.9\times10^{-5}$ & $3.2\times10^{-6}$ & $8.5\times10^{-7}$\\
$(1,3)$ & $6.8\times10^{-5}$ & $1.8\times10^{-5}$ & $3.1\times10^{-6}$ & $8.2\times10^{-7}$\\
$(2,3)$ & $3.6\times10^{-5}$ & $8.6\times10^{-6}$ & $1.4\times10^{-6}$ & $6.7\times10^{-7}$\\
\bottomrule
\end{tabular}
\label{devtab}
\end{table}
Being relative to the size of each interface, these deviations are comparable from one interface to another. They are already small on the coarsest mesh and decrease under refinement, which supports the conjecture that the interfaces are exactly spherical, and planar between $2$ and $3$.

To assess stability, we computed the eigenvalues of the Hessian matrix for the same discretisations (Table~\ref{eigtab}).
\begin{table}[H]
\centering
\renewcommand{\arraystretch}{1.2}
\caption{Extreme eigenvalues of the Hessian matrix.}
\begin{tabular}{ccc}
\toprule
$h$ & Lowest eigenvalue & Highest eigenvalue\\
\midrule
$2\times10^{-2}$ & $1.4\times10^{-6}$ & $20$\\
$1\times10^{-2}$ & $1.7\times10^{-7}$ & $17$\\
$4\times10^{-3}$ & $1.2\times10^{-8}$ & $19$\\
$2\times10^{-3}$ & $1.2\times10^{-9}$ & $23$\\
\bottomrule
\end{tabular}
\label{eigtab}
\end{table}
The Hessian matrix is positive definite for every discretisation tested. The lowest eigenvalue decreases roughly like $h^3$ as the mesh is refined, which is consistent with the corresponding modes being tangential motions of the vertices along the interfaces: such motions do not change the continuous surfaces, and their stiffness vanishes as $h\to0$. These results support, numerically, the stability of the cluster.

\section{Natural minimiser}\label{natmin}
\begin{figure}[H]
\centering
\includegraphics[width=0.32\textwidth]{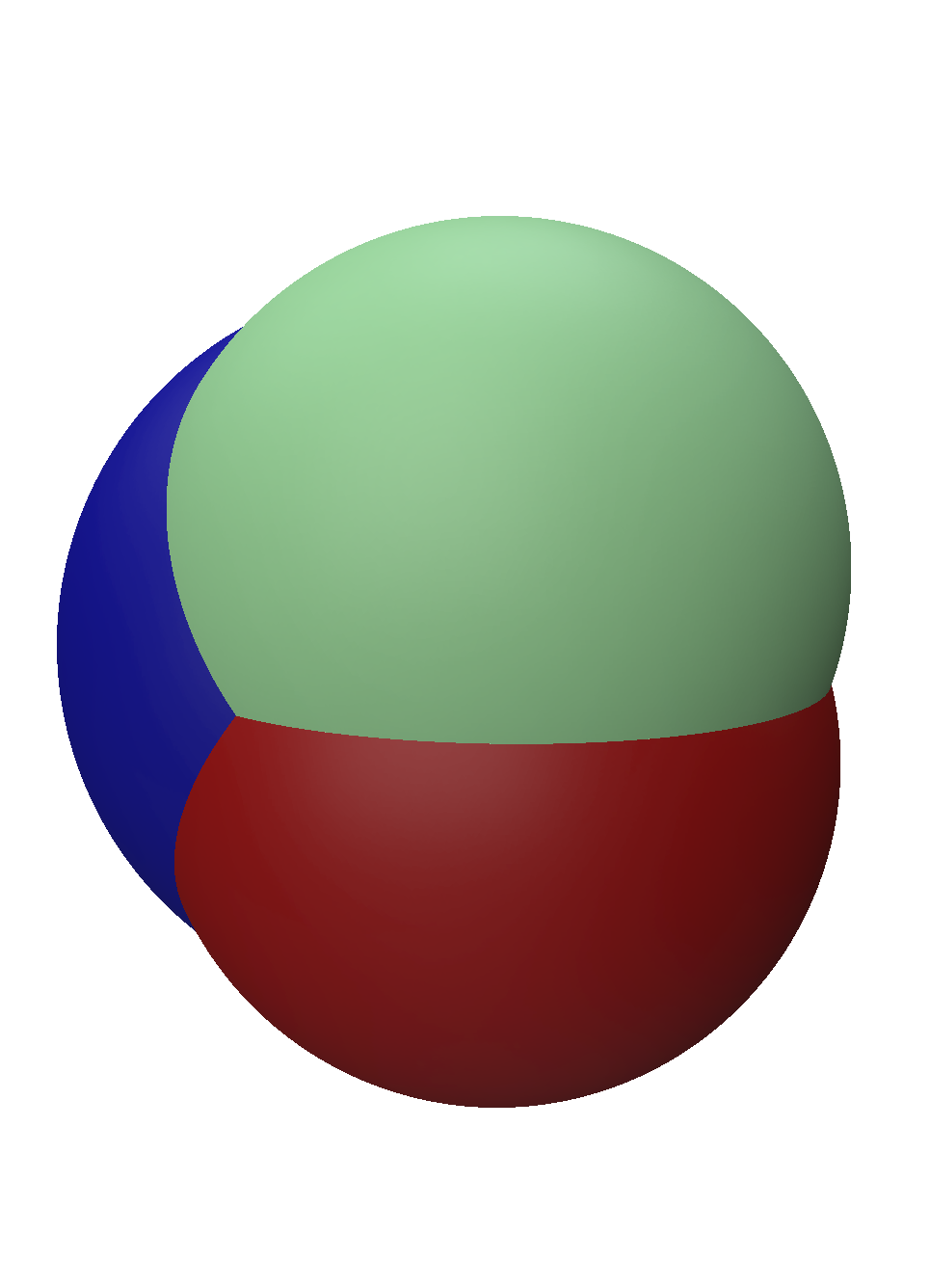}\hfill
\includegraphics[width=0.32\textwidth]{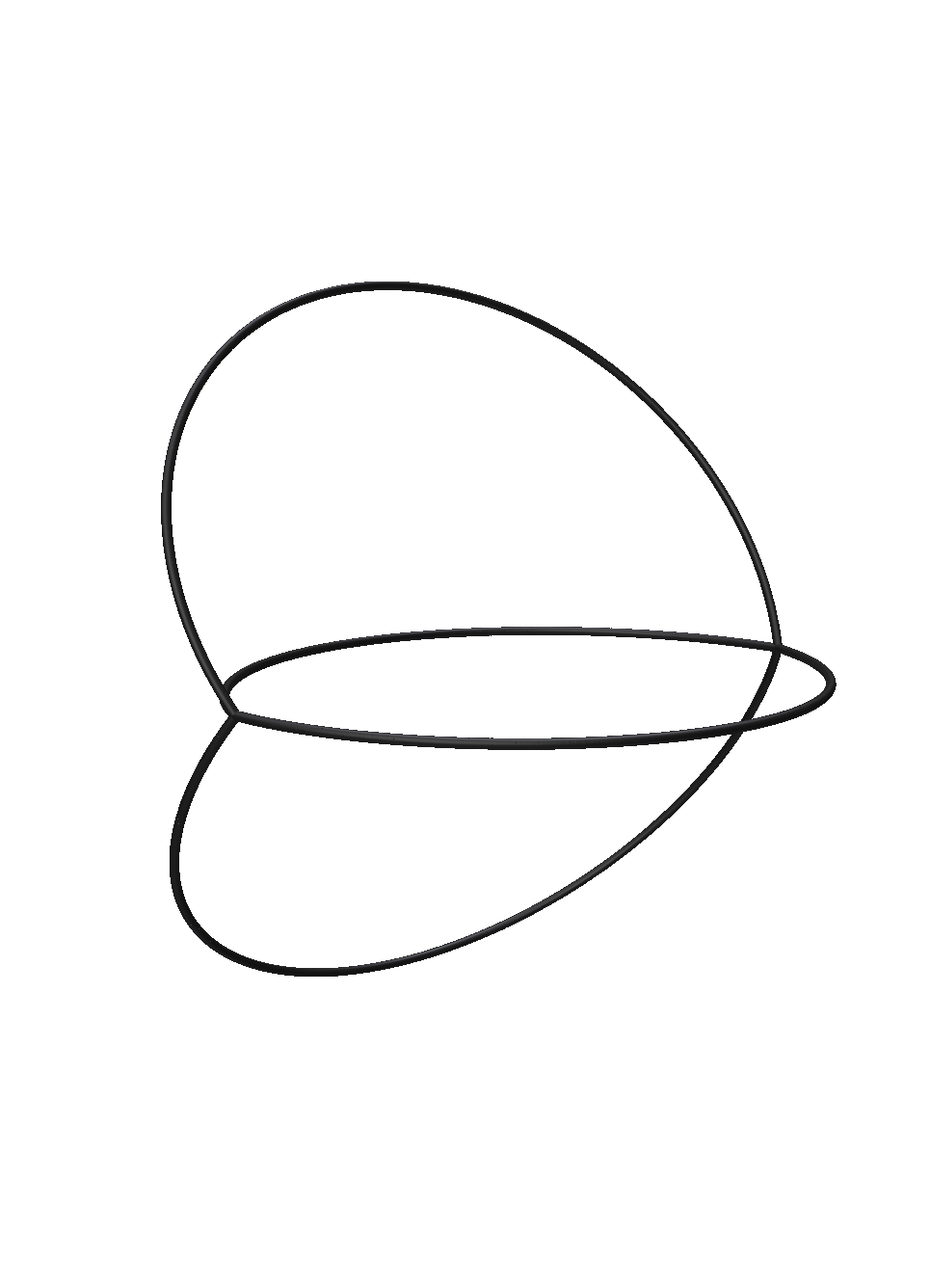}\hfill
\includegraphics[width=0.32\textwidth]{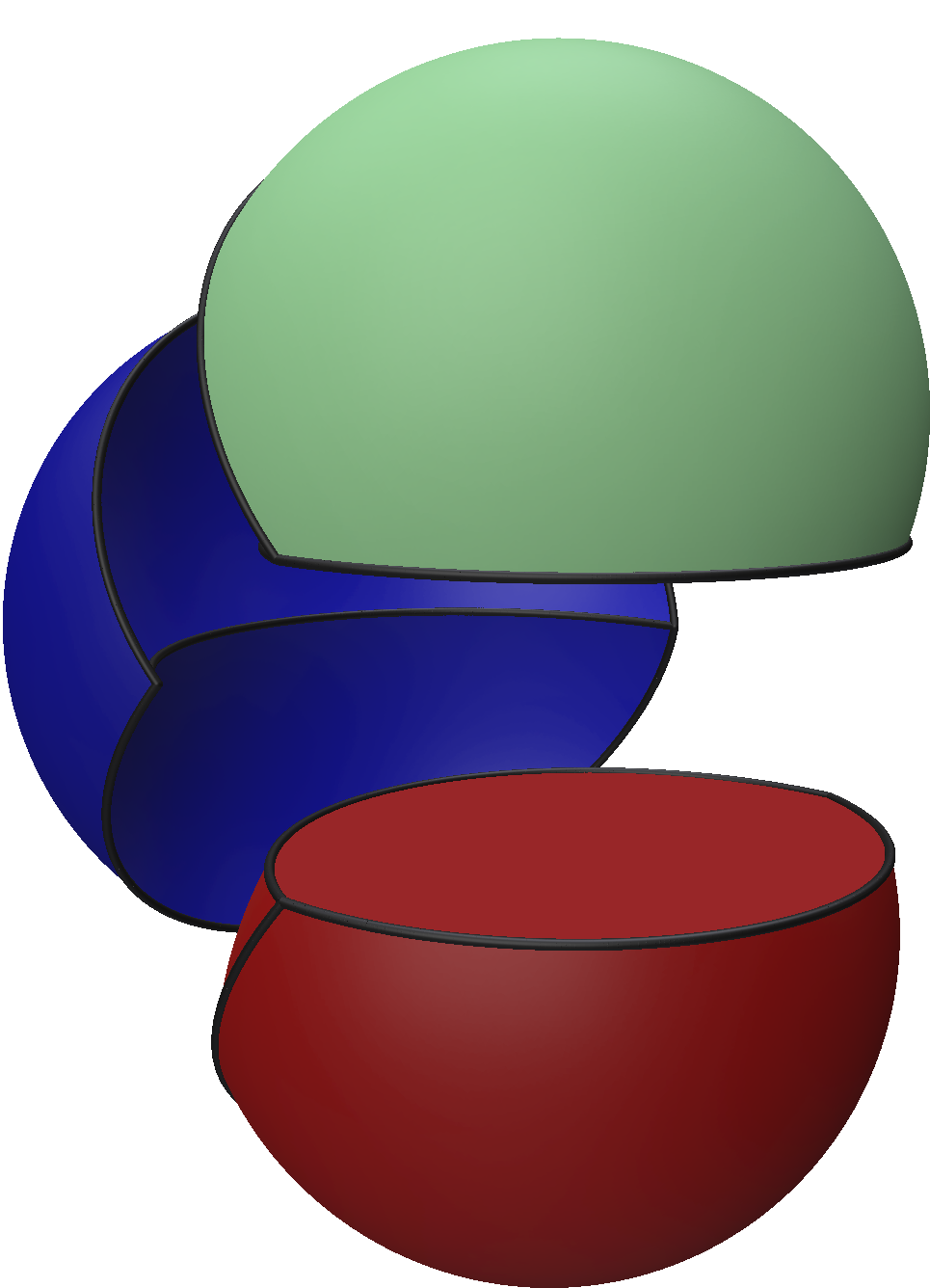}\\[2pt]
\includegraphics[width=0.32\textwidth]{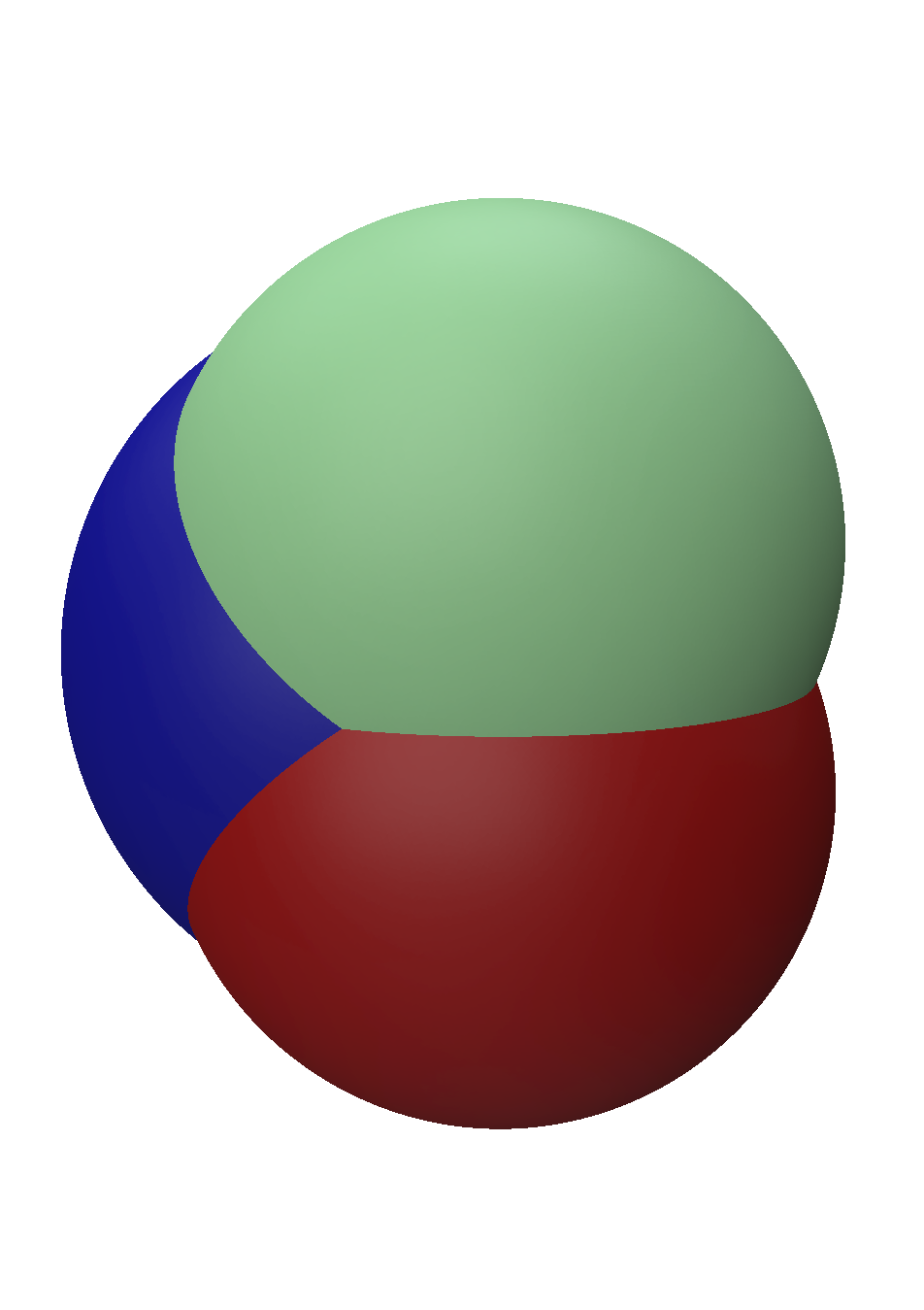}\hfill
\includegraphics[width=0.32\textwidth]{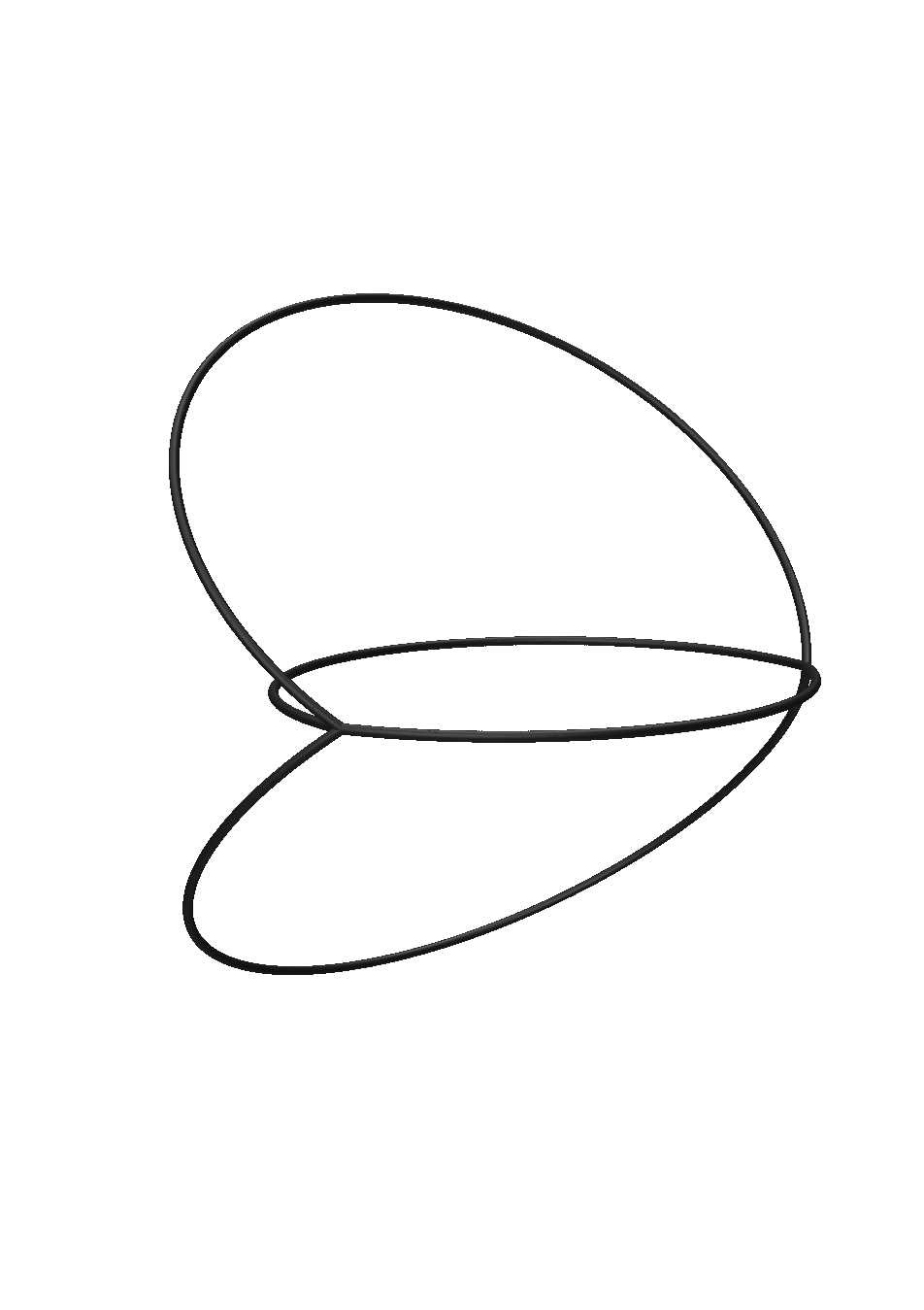}\hfill
\includegraphics[width=0.32\textwidth]{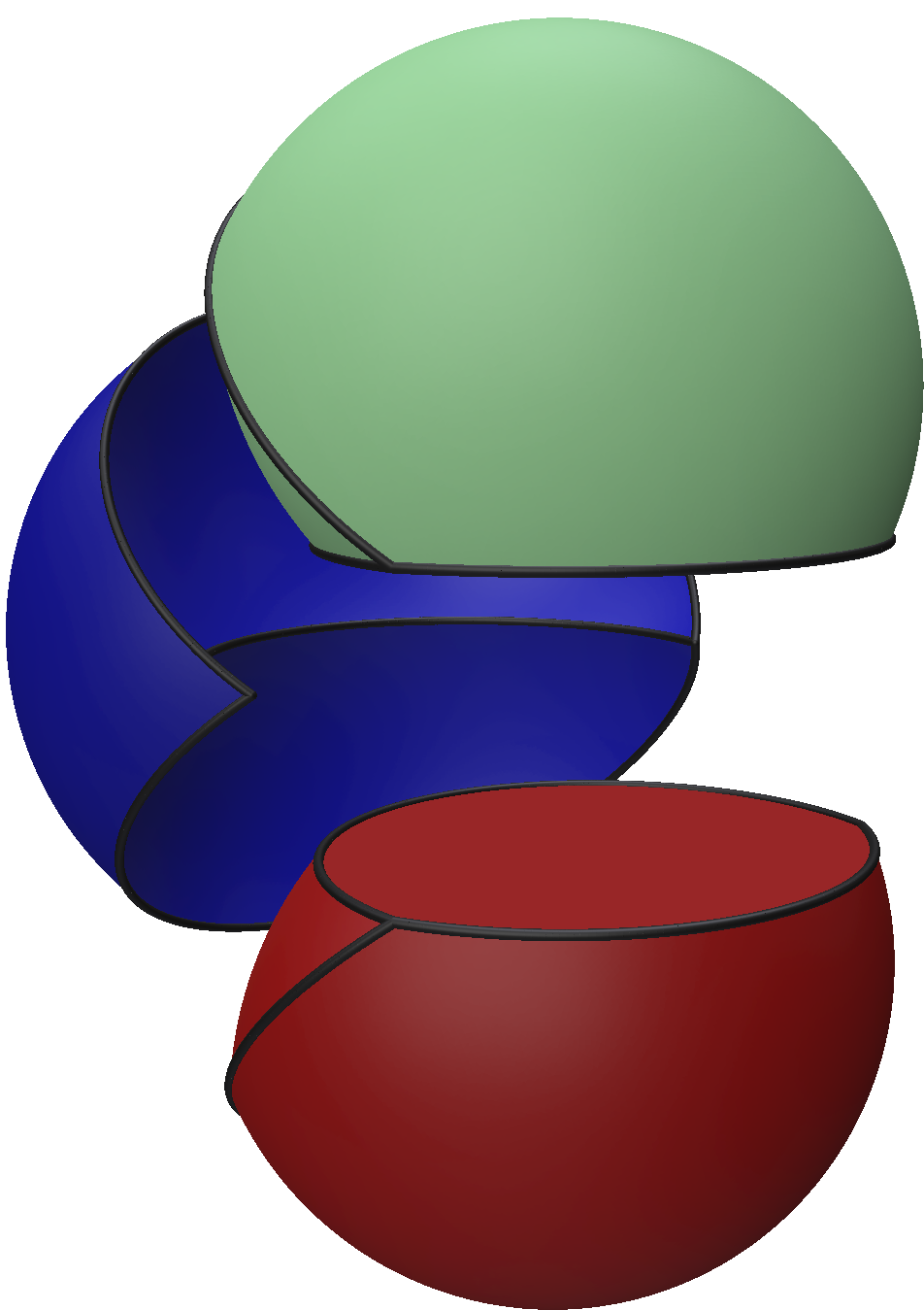}\\[2pt]
\includegraphics[width=0.32\textwidth]{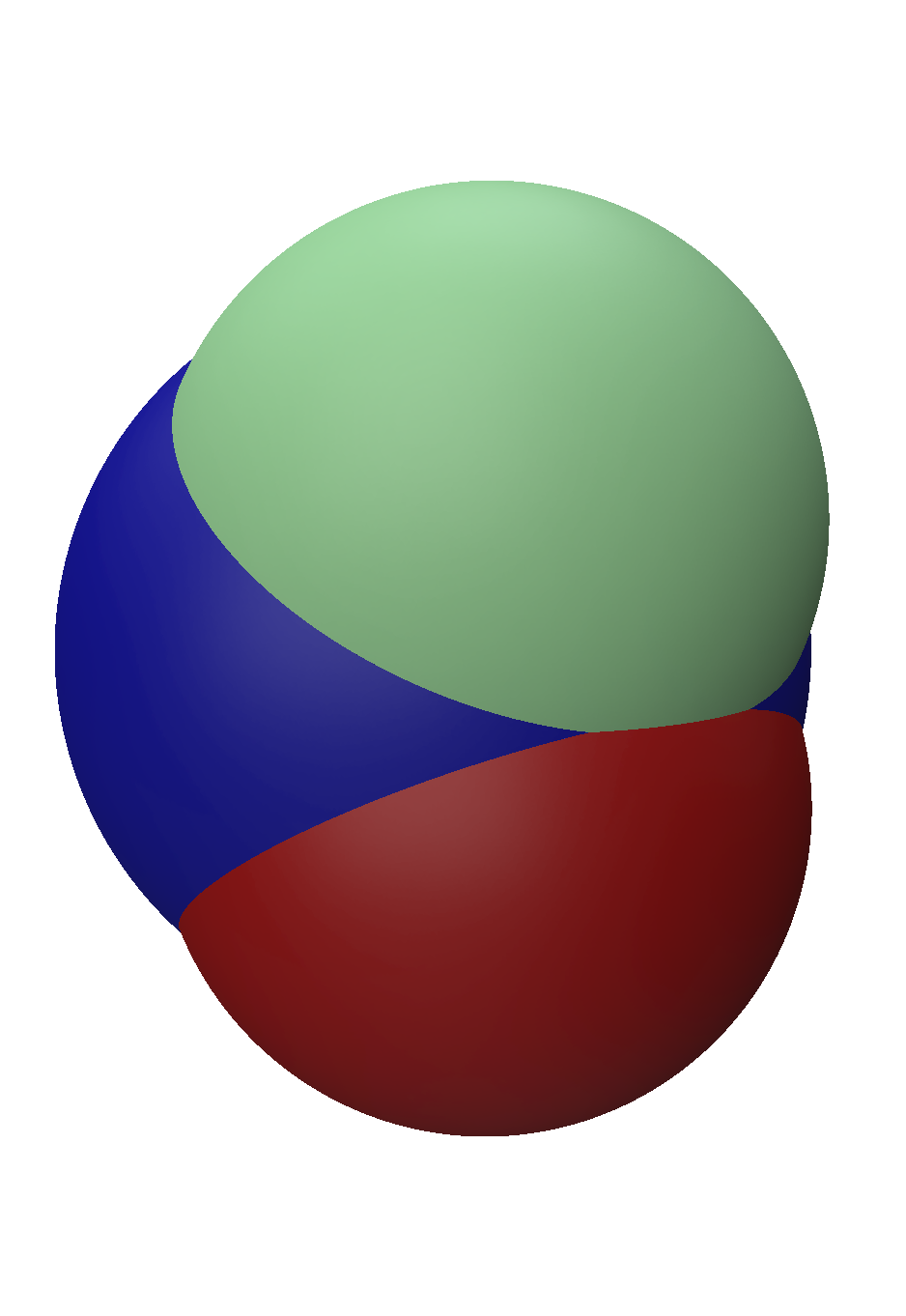}\hfill
\includegraphics[width=0.32\textwidth]{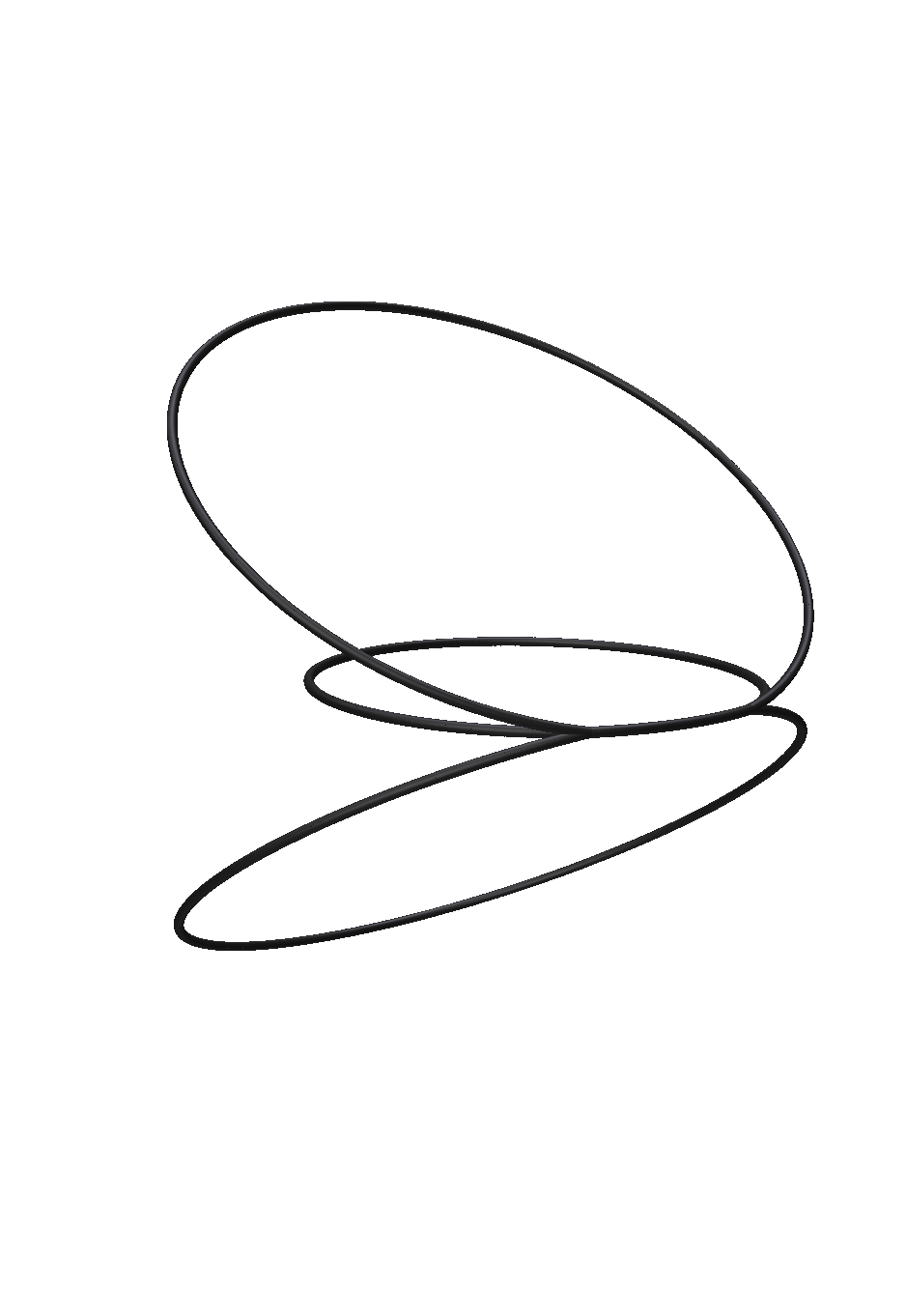}\hfill
\includegraphics[width=0.32\textwidth]{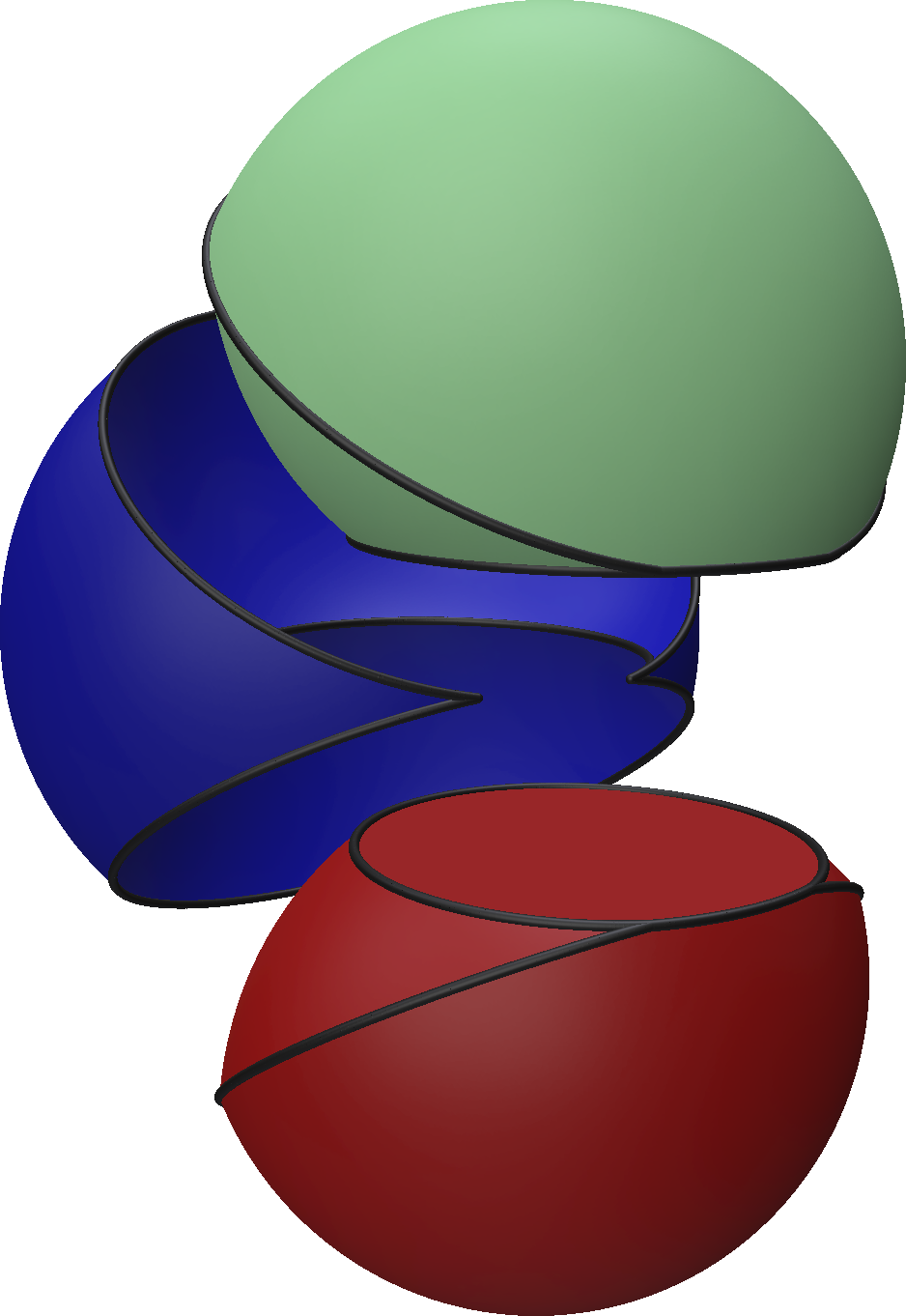}
\caption{From left to right: cluster, triple lines, exploded view. From top to bottom: $\gamma_{23}=1$, $\gamma_{23}=1.3$, $\gamma_{23}=1.55$.}
\label{varten}
\end{figure}

\begin{figure}[H]
\centering
\includegraphics[width=0.32\textwidth]{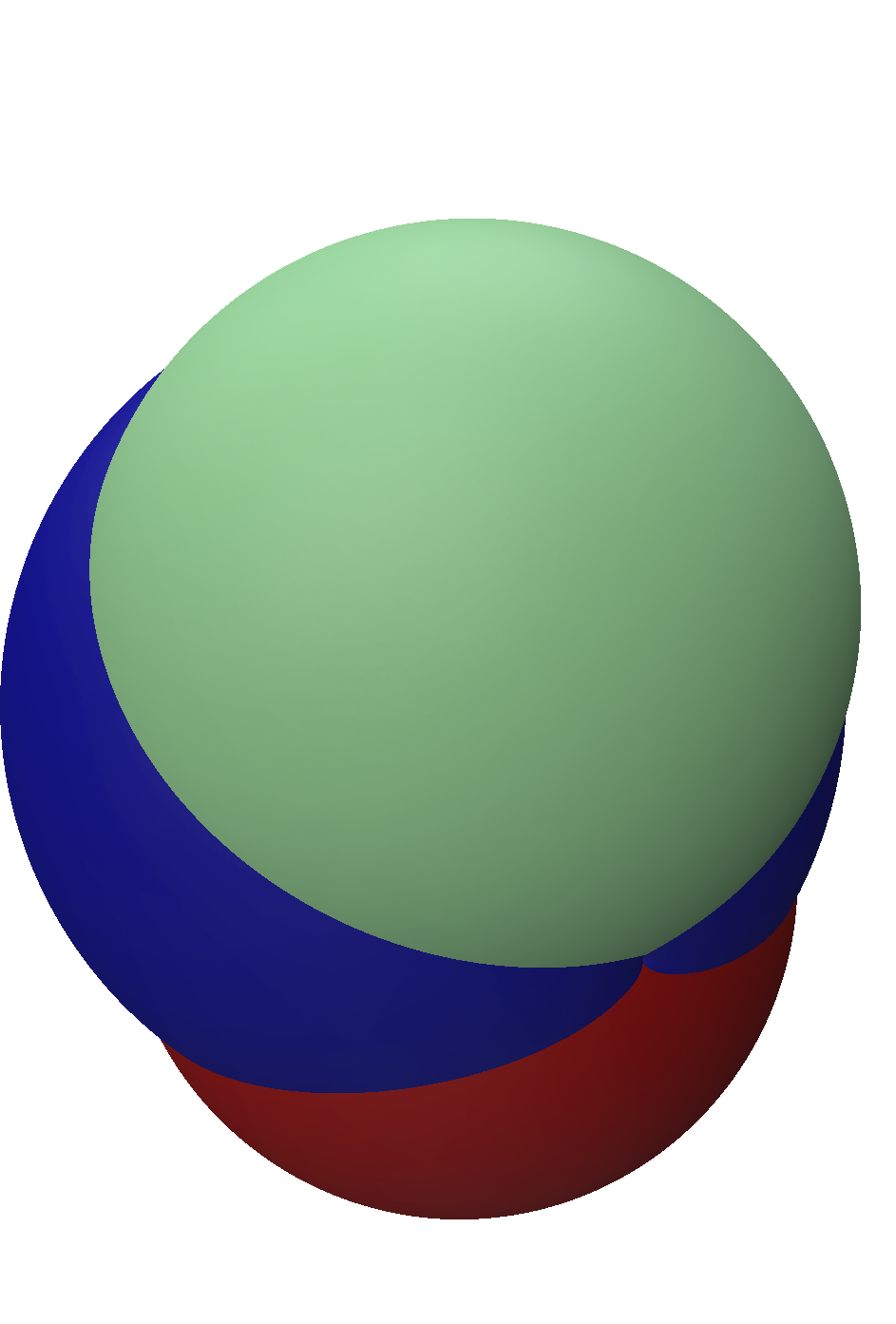}\hfill
\includegraphics[width=0.32\textwidth]{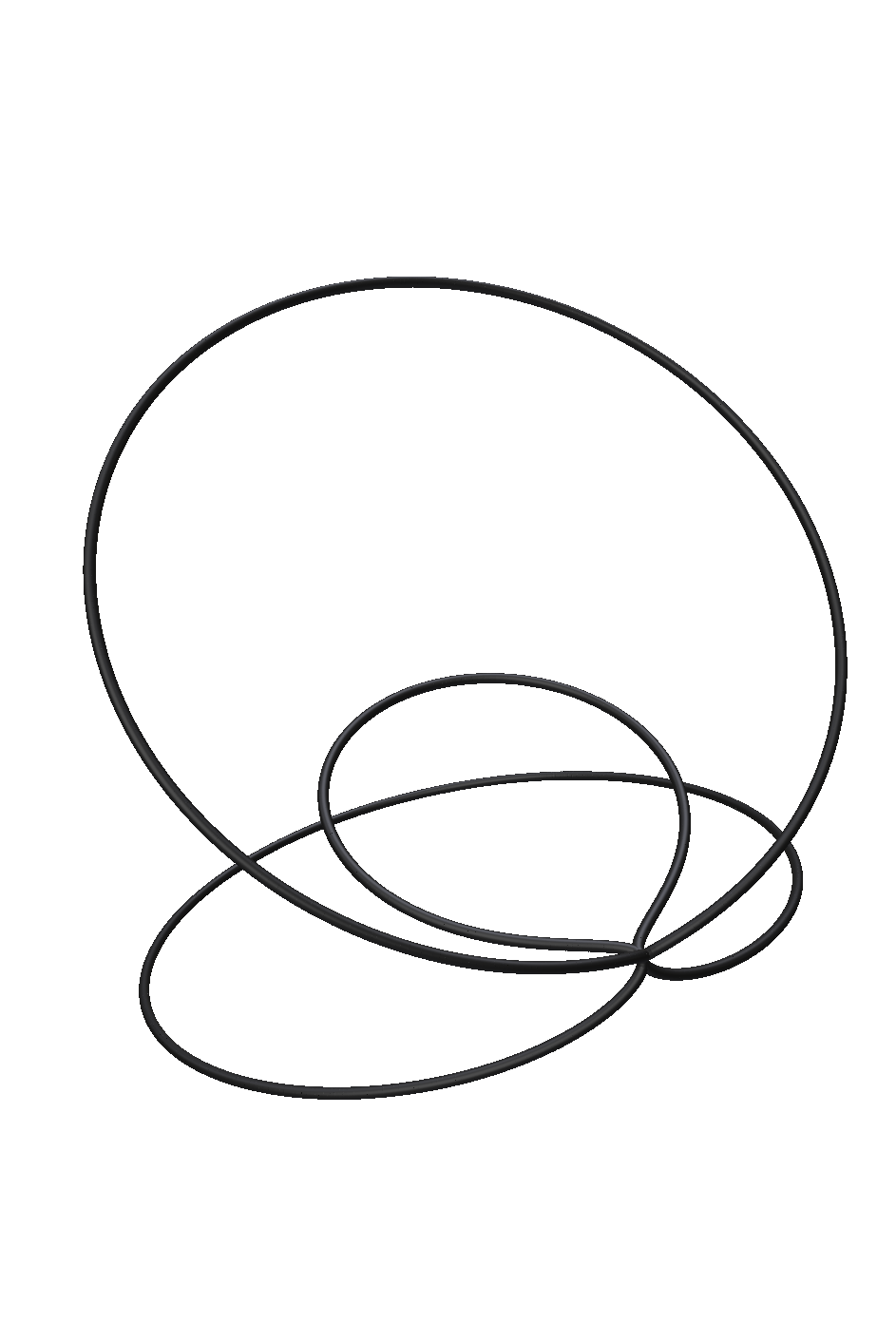}\hfill
\includegraphics[width=0.32\textwidth]{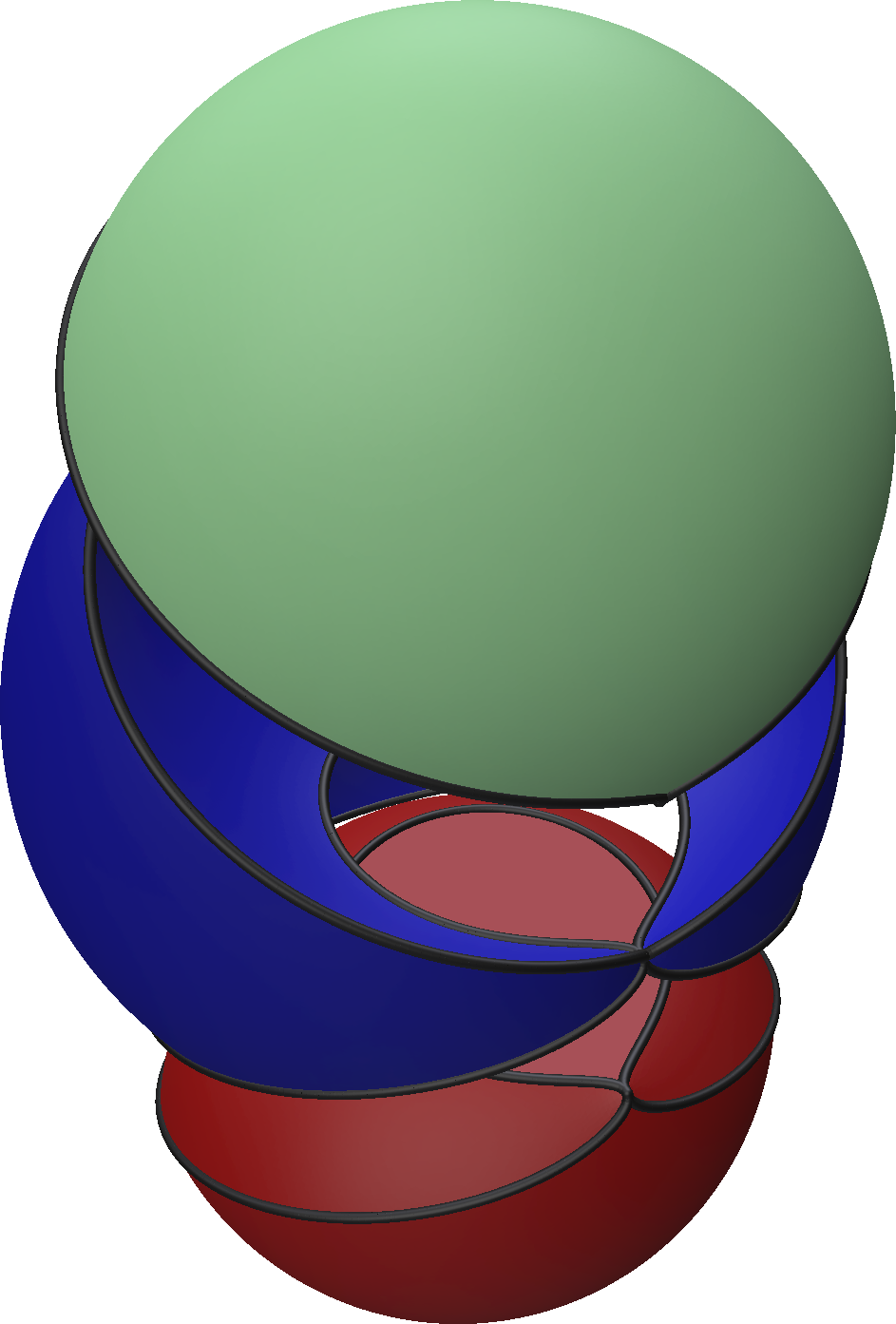}
\caption{Cluster with a sixfold vertex, $\gamma_{23}=1.8$. From left to right: cluster, triple lines, exploded view.}
\label{topop}
\end{figure}

We have not proved that the cluster of Figure~\ref{endclu} is the only energy minimiser, nor, therefore, that it is the global one. We nevertheless give here a reason why it may be regarded as a natural minimiser rather than merely an exotic configuration. Consider again the three immiscible fluids above, but let the surface tension $\gamma_{23}$ vary. For $0<\gamma_{23}<0.36\sqrt{19}\approx1.57$, the surface tensions satisfy the triangle inequalities and their Cayley--Menger determinant \eqref{came} is positive, so that a cluster with the topology of a standard triple bubble may be sought. We computed the stable configurations for $\gamma_{23}=1$, $\gamma_{23}=1.3$ and $\gamma_{23}=1.55$. As can be seen in Figure~\ref{varten}, the triple line $(0,2,3)$ becomes shorter as $\gamma_{23}$ approaches $0.36\sqrt{19}$.
Now increase $\gamma_{23}$ to $1.8$ and compute the configuration without popping any edge or vertex. The triple line $(0,2,3)$ degenerates into a sixfold vertex, which is not minimal in the soap-film sense. For $h=10^{-2}$, the energy is about $9.136$; the Hessian matrix is then positive definite, and Newton's method based on it produces no noticeable change (Figure~\ref{topop}).
Popping the sixfold vertex with the Surface Evolver command \texttt{o} tends to restore the topology of a standard triple bubble, which cannot lower the energy for these surface tensions. Instead, one can first activate the \texttt{pop\_to\_face} toggle and then apply the command \texttt{o}. This creates a facet having body $1$ as both front body and back body, which can be removed with the command \texttt{dissolve facet where frontbody==1 and backbody==1}. Fluid $1$ then acquires the topology of a solid torus, and the energy decreases. The cluster can subsequently be evolved to the configuration of Figure~\ref{endclu}. With the same discretisation $h=10^{-2}$, the energy is about $9.132$. Since the energy difference is small (about $0.04\%$), the two energies are compared in Table~\ref{entab} for several discretisations.
\begin{remark}
If the discretisation is fine enough, the ends of the triple lines $(0,1,2)$, $(0,1,3)$ and $(1,2,3)$ may share edges of valence greater than $3$. To obtain a single sixfold vertex, one can first use \texttt{delete edges where valence>3} and then proceed as described previously.
\end{remark}
\begin{table}[H]
\centering
\renewcommand{\arraystretch}{1.2}
\caption{Energy of the two clusters for several discretisations.}
\begin{tabular}{ccc}
\toprule
$h$ & Cluster with sixfold vertex & Cluster with torus bubble\\
\midrule
$2\times10^{-2}$ & $9.13620$ & $9.13231$\\
$1\times10^{-2}$ & $9.13594$ & $9.13210$\\
$4\times10^{-3}$ & $9.13587$ & $9.13204$\\
$2\times10^{-3}$ & $9.13586$ & $9.13203$\\
\bottomrule
\end{tabular}
\label{entab}
\end{table}
\section{Data files}
All simulation results, as well as the Surface Evolver configuration files and the Python scripts used to generate the configurations with some flexibility, are available on \href{https://doi.org/10.5281/zenodo.24867466}{Zenodo}. An independent viewer based on Polyscope \cite{polyscope}, together with multimaterial mesh versions of the Surface Evolver dump files (in the format used by MultiTracker \cite{multitracker}), is also provided.

\section{Conclusion}
We have described a cluster of three immiscible fluids that contains a torus bubble. For the surface tensions \eqref{torsurften}, the Cayley--Menger determinant of the surface tensions is negative, so that no cluster with the topology of a standard triple bubble can be even a local energy minimiser. The configuration obtained instead with the Surface Evolver -- the double bubble $2$--$3$ surrounded by the torus-shaped bubble $1$ -- is numerically stable, its Hessian matrix being positive definite for every discretisation tested, and its geometry is simple: the interfaces appear to be spherical or planar, and the cluster possesses two orthogonal planes of symmetry and satisfies Plateau's laws.

This example seems to be the simplest cluster known to contain a bubble of genus greater than $0$, and it is optimal in the number of fluids involved: by \cite{lawlor}, two immiscible fluids cannot produce a torus bubble. It is also natural rather than merely exotic, in the sense that it is reached by a continuous increase of the single surface tension $\gamma_{23}$: the triple line $(0,2,3)$ of the standard triple bubble shrinks to a point as $\gamma_{23}$ approaches $0.36\sqrt{19}$, and the toroidal topology is precisely what the resulting sixfold vertex resolves into when the energy is allowed to decrease.

Several questions remain open. We have not proved that this cluster is the global energy minimiser, nor even that it is a local one, and our evidence for stability is numerical rather than analytical. The apparent sphericity of the interfaces and the two planes of symmetry are likewise observed rather than established; a proof that the cluster is bounded by pieces of spheres and a plane, and an analytic description of its geometry, would be desirable.

\bibliography{torus}

@article{almgren-taylor,
       author = {{Almgren}, Frederick J. and {Taylor}, Jean E.},
        title = "{The Geometry of Soap Films and Soap Bubbles}",
      journal = {Scientific American},
         year = 1976,
        month = jul,
       volume = {235},
       number = {1},
        pages = {82-93},
          doi = {10.1038/scientificamerican0776-82},
}

@article{brakke,
author = {Kenneth A. Brakke},
title = {{The {S}urface {E}volver}},
volume = {1},
journal = {Experimental Mathematics},
number = {2},
publisher = {A K Peters, Ltd.},
pages = {141 -- 165},
year = {1992},
}

@misc{delbary_2025,
      title={Stable soap bubble clusters with multiple torus bubbles}, 
      author={Delbary, Fabrice},
      year={2025},
      eprint={2503.02736},
      archivePrefix={arXiv},
      primaryClass={math-ph},
      url={https://arxiv.org/abs/2503.02736}, 
}

@misc{delbary_2026,
      title={Stable soap bubble clusters with multiple torus bubbles: getting a bit more exotic}, 
      author={Delbary, Fabrice},
      year={2026},
      eprint={2602.02580},
      archivePrefix={arXiv},
      primaryClass={physics.pop-ph},
      url={https://arxiv.org/abs/2602.02580}, 
}

@misc{hallberg_bulatov_reed_kumar,
      title={Frustrated junctions in interfacial networks}, 
      author={Håkan Hallberg and Vasily V. Bulatov and Bryan W. Reed and Mukul Kumar},
      year={2026},
      eprint={2609.29030},
      archivePrefix={arXiv},
      primaryClass={cond-mat.mtrl-sci},
      url={https://arxiv.org/abs/2609.29030}, 
}

@article{hutchings-morgan-ritore-ros,
 ISSN = {0003486X},
 URL = {http://www.jstor.org/stable/3062123},
 author = {Michael Hutchings and Frank Morgan and Manuel Ritor\'{e} and Antonio Ros},
 journal = {Annals of Mathematics},
 number = {2},
 pages = {459--489},
 publisher = {Annals of Mathematics},
 title = {Proof of the Double Bubble Conjecture},
 urldate = {2024-12-09},
 volume = {155},
 year = {2002},
 doi = {10.2307/3062123},
}

@article{lawlor,
author={Lawlor, Gary R.},
title={Double Bubbles for Immiscible Fluids in $\mathbb{R}^n$},
journal={Journal of Geometric Analysis},
year={2014},
month={Jan},
day={01},
volume={24},
number={1},
pages={190-204},
issn={1559-002X},
doi={10.1007/s12220-012-9333-1},
url={https://doi.org/10.1007/s12220-012-9333-1}
}

@article{milman-neeman,
  author   = {Milman, Emanuel and Neeman, Joe},
  title    = {The structure of isoperimetric bubbles on $\mathbb{R}^n$ and $\mathbb{S}^n$},
  journal  = {Acta Mathematica},
  volume   = {234},
  number   = {1},
  pages    = {71--188},
  year     = {2025},
  doi      = {10.4310/ACTA.2025.v234.n1.a2},
  url      = {https://link.intlpress.com/JDetail/1899516958035783682}
}

@book{morgan-book,
  title={Geometric Measure Theory: A Beginner's Guide},
  author={Morgan, F.},
  isbn={978-0-12-804489-6},
  year={2016},
  publisher={Academic Press},
  doi={10.1016/C2015-0-01918-9},
}

@article{multitracker,
    author = "Fang Da and Christopher Batty and Eitan Grinspun",
    title = "Multimaterial Mesh-Based Surface Tracking",
    journal = {ACM Trans. on Graphics (SIGGRAPH North America 2014)},
    year = 2014
}

@book{plateau,
  title={Statique exp\'erimentale et th\'eorique des liquides soumis aux seules forces mol\'eculaires},
  author={Plateau, Joseph},
  year={1873},
  publisher={Gauthier-Villars},
  address={Paris},
  note={English translation: {\em Experimental and Theoretical Statics of Liquids Subject to Molecular Forces Only}},
}

@misc{polyscope,
  title = {Polyscope},
  author = {Nicholas Sharp and others},
  note = {www.polyscope.run},
  year = {2019}
}

@article{taylor,
 ISSN = {0003486X, 19398980},
 URL = {http://www.jstor.org/stable/1970949},
 author = {Jean E. Taylor},
 journal = {Annals of Mathematics},
 number = {3},
 pages = {489--539},
 publisher = {[Annals of Mathematics, Trustees of Princeton University on Behalf of the Annals of Mathematics, Mathematics Department, Princeton University]},
 title = {The Structure of Singularities in Soap-Bubble-Like and Soap-Film-Like Minimal Surfaces},
 urldate = {2025-02-10},
 volume = {103},
 year = {1976}
}

@article{white,
author={White, Brian},
title={Existence of least-energy configurations of immiscible fluids},
journal={The Journal of Geometric Analysis},
year={1996},
month={Mar},
day={01},
volume={6},
number={1},
pages={151-161},
issn={1559-002X},
doi={10.1007/BF02921571},
url={https://doi.org/10.1007/BF02921571}
}
\end{document}